# Formal Virology: When Computability Theory Meets Computer Viruses[*]

Luis M. Augusto

December 4, 2026

Independent Researcher

https://orcid.org/0000-0001-9097-5722

luis.ml.augusto@gmail.com

**Abstract**

*The first formal approaches to computer viruses emerged in the 1980s. These approaches employed the formal methods and results of computability theory in what can be seen as a highly successful marriage. Although signature scanners soon became a commercial silver bullet that dispensed with formalisms, it was formal virology that first provided us with the general result of the undecidability of viral detection and a precise notion of viral infection in a computer system. In this paper, we review these core findings, as well as recent contributions to formal virology, namely as far as the propagation of non-evolving viruses is concerned.*

## 1 Introduction

### 1.1 Formal Computer Virology

*Malware*, abbreviating the expression *malicious software*, is an umbrella word for code that is written with malicious intent, namely the unauthorized access to computer systems with a view to causing some kind of harm or damage; an obvious synonym frequently found in the literature is *malicious code* (e.g., Guess & Salveggio, 2009; Szor, 2005). The technological means to detect, analyze, and eradicate malware are called *anti-malware technology* (AMT). Malware can be said to be successful if it evades AMT. A particular type of malware is constituted by *computer viruses* (henceforth often just *viruses*), programs that infect files and other programs in a system by replicating themselves and their payloads (e.g., deletion or corruption of files, miscompilation of programs, etc.); the AMT dedicated to the detection, analysis, and eradication of viruses is called *antivirus technology* (AVT) (e.g., Cobb & Myers, 2009). The field that studies computer viruses and other malware with a view to developing AMT is called *computer virology*.

Kraus (1980) can be said to be the founding work of computer virology, but this Master's thesis remained essentially unknown until recently, because its publication was forbidden by the

[*] Published as a working paper in $\Omega$ ::=*Journal of Formal Languages*, *2*, 66-89. Submitted for standard publication.

German government upon its completion.[1] This work already employed the language and methods of mathematics, namely of computability theory, so that it can actually be considered the originator of *formal virology*. The first “authorized” formal approaches to computer virology emerged in the mid-1980s with the work of F. Cohen and his Ph.D. supervisor L. M. Adleman; their groundbreaking approaches employed the methods and results of computability theory in what can be said a highly successful marriage. It was formal virology that first provided us with the general result of the undecidability of viral detection (Cohen, 1986), which entails that virus detection is a case-by-case chore, and precise notions of viral pathogenicity and contagiousness (Adleman, 1990), which segregate viruses from other malware in a formal typology.

In this paper, we review these core findings of formal virology, as well as recent work that follows in the footsteps of these “founding fathers.” Although signature scanners soon became a commercial silver bullet, new viruses have developed in the wild in such ways that rendered them useless for their detection, and computer virologists are again turning to formal (also: abstract) approaches to AMT; see, for instance, Augusto (2026a), Dechaux & Filiol (2016), Gladychev (2019), and Martinelli et al. (2017).[2] Additionally, it is predictable that, as AMT succeeds eventually in tackling these new viral creations, virus designers will turn to formalisms for further, more advanced ways of evading AMT. Although AMT evasion has been achieved mainly by viral evolution (also: mutation), it is also possible that new concealment methods will be explored for non-evolving viruses, and this justifies our focusing on these latter viruses (lest they come back with a formal vengeance); formal approaches to evolving viruses will be discussed in a sequel to this work (Augusto, forthcoming).[3]

A final introductory remark: In the AMT literature, it became usual since Adleman (1990) to speak of *abstract theories* of computer viruses whenever they are approached in the framework of computability or, as this is also known, recursive function theory. In this framework, one speaks for instance of *abstract detection* (e.g., Bonfante et al., 2005a-b, 2006). We remark, however, that the coinage “abstract theory”, as well as “abstract virology”, might not be the most adequate for both recent and current approaches that increasingly conjoin computability theory with formal languages and automata theory, and thus do not really, or only partly, abstract from platforms and programming languages. Additionally, many a researcher in the field of computer virology will shy away at the label “abstract virology”; in contrast, most researchers will be familiar with the terminology of formalisms, which typically integrate these abstractions—implicitly or explicitly—via the Turing machine in particular, even if they in principle challenge them (e.g., Anderson et al., 1998; van Zelst, 2008).[4] Thus, it is not surprising to see the growing use of the terms “formal” or “formalization” in (theoretical) computer virology, as already mentioned.[5]

[1] A translation of this work into English is Kraus (2009).

[2] For earlier work, see Beaucamps (2008), Bonfante et al. (2005a-b, 2006, 2007), and Filiol (2005, 2007a-c).

[3] We remark that speaking of evolving viruses is a redundancy if one considers the analogy with the “biological” viruses: As Kraus (2009) points out, these viruses share with self-reproducing programs self-reproduction and mutation as distinctive characteristics.

[4] In any case, and because this is not the place to quibble over this, we shall take “abstract” as a synonym for “formal” in the field of computer virology.

[5] This is actually in contrast to the long neglect the formal approach has been met with since Cohen and Adleman’s formalizations. For instance, Szor (2005), a very influential book in computer viruses, states: “The mathematical model [in Cohen (1984)] does not have much practical use for today’s researcher. It is a rather general description of what a computer virus is.” But, *the times they are a’ changin’*, as the refrain goes.

```
program compression-virus:=
{01234567;

subroutine infect-executable:=
    {loop:file = get-random-executable-file;
    if first-line-of-file = 01234567 then goto loop;
    compress file;
    prepend compression-virus to file;
    }

main-program:=
    {if ask-permission then infect-executable;
    decompress the-rest-of-this-file into tmpfile;
    run tmpfile;}
}
```

Figure 1: A compression virus in pseudo-code. (Source: Cohen, 1986.)

## 1.2 Self-Replication as the Hallmark of a Computer Virus

Above, we associated viral payloads with malicious or damaging behaviors, but in fact payloads can be beneficial (e.g., compression of file size; see Fig. 1) or just recreational (e.g., display of animations), so it is not the nature of the payload that defines a virus. As a matter of fact, viruses have a large scope of behaviors (see, e.g., Cohen, 1990) and a virus need not even have a payload. Hence, what defines a virus is essentially *self-replication*, which can be seen as an infectious or contagious/pathogenic process within a computer system (i.e. it changes the system's programs and files by attaching itself to them or riding on their back), especially when it is unauthorized. In other words, what sets viruses apart from other self-reproducing programs is the lack of consent by the system's operator (Ludwig, 1998). As an illustration, Figure 2 displays the algorithmic procedure of an overwriting virus, i.e. a self-reproducing program that replaces (part of) the host program by its own code; when run, this small virus will destroy every COM file in a current directory.

1. **An infected program is loaded and executed by DOS.**
2. **The virus starts execution at offset 100H in the segment given to it by DOS.**
3. **The virus searches the current directory for files with the wildcard “*.COM”.**
4. **For each file it finds, the virus opens it and writes its own 44 bytes of code to the start of that file.**
5. **The virus terminates and returns control to DOS.**

Figure 2: Infection process by an overwriting virus. (Source: Ludwig, 1998.)

As emphasized in Szor (2005), a virus does not necessarily modify another program's code, as companion viruses aptly illustrate against Cohen's original definition of a virus (see Subsubsection 3.1.1 below): These viruses do not include a copy of themselves within other programs, creating instead an additional file in such a way that whenever an infected program is executed by the user the additional file gets to be executed first (see Fig. 3).[6]

All this justifies that in our elaboration below we focus on formal accounts of *viral propagation*, or how a non-evolving virus self-replicates in a computer system.

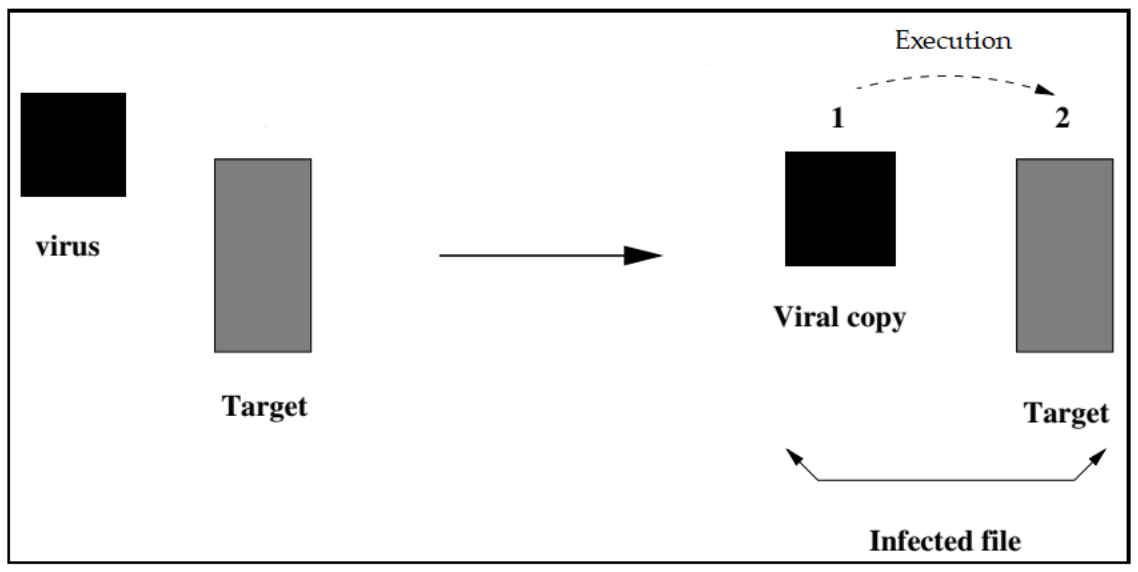

Figure 3: Companion virus infection mode. (Adapted from Filiol, 2005.)

# 2 Computability Background[7]

## 2.1 Computable Functions and Kleene's Theorems

Computable (also: recursive) functions play a core role in the present paper.[8] For the sake of self-containment, we review briefly the terminology and notation on functions required for this paper and we then proceed to the results in computability theory that will be invoked in it.

**Definition 1.** A *function* (or *mapping*) $f$ defined on two sets $A$ (the *domain* of $f$) and $B$ (the *range* of $f$), denoted by $f : A \longrightarrow B$, is a subset $C \subseteq (A \times B)$ such that for each $x \in (A = Dom\,(f) = W_f)$ there is one and only one *pair* in $C$ of the form $(x, y)\,, y \in (B = Range\,(f) = E_f)$, such that $f(x) = y$ is the *value* of $f$ when given input $x$. A function $f : A \longrightarrow B$ is said to be *defined at* $x \in A$ (written $f(x) \downarrow$), $A$ is the *domain of definition* of $f$, if the value $f(x) = y \in B$ is calculable; otherwise, $f$ is said to be *undefined at* $x$ (written $f(x) \uparrow$). A function is $f$ is said to be *computable* if we have for every $x$

$$f(x) = \begin{cases} 1 & \text{if } f(x) \downarrow \\ 0 & \text{if } f(x) \uparrow \end{cases}$$

[6] To be sure, this is a matter of interpretation, as one can consider that a program is indeed modified if its code is run only after a viral program that associates itself to it in such a way that the viral code *together* with the target program are seen as the infected file.

[7] For the sake of notational consistency, we adapt other authors' notation to ours, which follows the standard notation of computability theory. We do not assume the reader is knowledgeable of computability theory. The aim of this Section is to provide the reader with the essential aspects of computability theory that are of import for the present work. With this objective in mind, the proofs of statements are often informal, shorter than standard ones, or even not given at all; the reader is referred to the cited computability literature for the standard formal proofs.

[8] *Computable* and *recursive* with respect to functions are not exactly synonyms (e.g., Augusto, 2026b). This said, in the present paper for historical reasons we shall consider that they are, and we shall take computability theory and recursion theory as one and the same field.

called the *characteristic function*; otherwise, if we have the *semi-characteristic function*

$$f(x) = \begin{cases} 1 & \text{if } f(x)\downarrow \\ \uparrow & \text{otherwise} \end{cases}$$

then $f$ is said to be *semi-computable*. Let $f : A \longrightarrow B$ be a function, $D \subseteq A$ and $E \subseteq B$. The *image of $D$ under $f$* is the subset $f(D) = \{f(x) \mid x \in D\}$. The *inverse image of $E$ under $f$* is the subset $f^{-1}(E) = \{x \mid f(x) \in E\}$. For $n \geq 1$, we say that $f$ is an $n$-ary function over a set $A$ if $f : A^n \longrightarrow A$, i.e. if $f(x_1, ..., x_n) \in A$ whenever $x_1, ..., x_n \in A$. (We often abbreviate $f(x_1, ..., x_n)$ as $f^n$ or $f(\overline{x})$.) We say that a function $f : A \longrightarrow B$ is *one-to-one*, or *injective*, when for all $x, y \in A$ if $x \neq y$, then $f(x) \neq f(y)$. Given two sets $A$ and $B$, a function $f$ that assigns to each element $x \in A'$, $A' \subset A$, exactly one element $y \in B$ is called a *partial function on $A$* (and is denoted by $\varphi$); if $f$ applies to the whole of $A$, then $f$ is a *total function*. Let now $f : A \longrightarrow B$ and $g : B \longrightarrow C$; then, the *composition of $f$ and $g$* is the function $g \circ f : A \longrightarrow C$ defined as $(g \circ f)(x) = g(f(x))$ for all $x \in A$.

According to Church's thesis (Church, 1936), a partial function $\varphi$ is computable, or effectively calculable, iff there is an algorithm for that end, for example, a computer program. The following formulation of Church's thesis (cf. Cooper, 2004) will prove to be useful:

**Definition 2.** A function $f$ is *computable* iff it is total and *effectively calculable*; it is *partial computable* iff it is effectively calculable.

Taken in a practical sense, Church's thesis states that if we can give a description of an algorithm to compute a function $f$, then we can find a description of $f$ as a partial computable function. By describing this algorithm as a (natural) number $e$, i.e. by arithmetizing it, we write $\varphi_e$ to denote that $e$ is an *index* of $\varphi$. A frequent arithmetization is via Gödelization, which outputs a Gödel number (an index) of a given function.

Each computable function has infinitely many indices, a result known as the Padding lemma, by attaching to index $e$ a finite number of redundant equations. A particularly important index—actually, a family of indices—is given by the following result known as *Kleene's fixed-point theorem*, so coined because it was firstly formulated in Kleene (1938):[9]

**Theorem 3.** *If $f$ is a computable function, there exists $k \in \mathbb{N}$ s.t. $\varphi_{f(k)} = \varphi_k$.*

*Proof.* By applying Church's thesis in the practical sense, we get a computable function $h$ s.t.

$$\varphi_{h(x)} = \varphi_{\varphi_x(x)}$$

where $\varphi_x(x)$ denotes the partial function with index $x$ over input $x$, i.e. the partial function that computes over its own index as input. (For each $x$, $h(x)$ is the index of a program that, on being given input $z$, first seeks to compute $\varphi_x(x)$ and then computes $\varphi_{\varphi_x(x)}(z)$ if $\varphi_x(x)\downarrow$.) Then, the composition $f \circ h$ has an index, for example, $f(h(x)) = \varphi_e(x)$ for all $x$. Make now $x = e$ in $\varphi_{f(h(x))} = \varphi_{\varphi_e(x)}$; we get

$$\varphi_{h(e)} = \varphi_{\varphi_e(e)} = \varphi_{f(h(e))}$$

and our fixed-point is $k = h(e)$. $\square$

[9] This theorem is also referred to in the standard literature as the recursion theorem (e.g., Rogers, 1967). When considering Kleene (1938), this is known as Kleene's first recursion theorem. Note that a fixed-point of a function $f(x)$ is an element $n$ s.t. $f(n) = n$. This can be generalized in the following way: Element $n$ is a fixed-point of a relation $R(x, y)$ if $R(n, n)$ holds.

In this formulation, this theorem simply means that the partial computable functions are closed under fixed-point definitions.

**Definition 4.** Let us now write $\varphi(x) \simeq \psi(x)$ to denote that both sides of the equation are equal as partial functions, i.e. either $\varphi(x)\downarrow$ and $\psi(x)\downarrow$ or $\varphi(x)\uparrow$ and $\psi(x)\uparrow$ and $\varphi(x) = \psi(x)$. We say that the symbol “$\simeq$” denotes *computational equivalence*.

With this definition at hand, we can reformulate the fixed-point theorem in the following way:

**Theorem 5.** *If $f$ is a computable function, there exists $k \in \mathbb{N}$ s.t. $\varphi_{f(k)} \simeq \varphi_k$ and $W_{f(k)} = W_k$.*

Note that this reformulation expresses that $f(k)$ and $k$ compute the same function; in particular, it is now obvious that $f(k)$ denotes a self-referential program with respect to the program with index $k$. Although the proof for this reformulation follows the general lines of the proof above (cf. Odifreddi, 1992), it is now crucial to read $\varphi_{f(e)}(x) \simeq \varphi_e(x)$ as: Transform the program $e$ according to $f$, and then apply the result to $x$.

The results above were all formulated for unary functions for the sake of simplicity. We now need to extend the arity of functions to $n > 1$ and we also need to introduce the notion of primitive computable function.

**Definition 6.** (Kleene, 1938) A *primitive computable function* is one that can be generated from the functions $z(x) = 0$, $s(x) = x + 1$, and $u_i^n(x_1, ..., x_n) = x_i$, known respectively as the zero, successor, and projection functions, by zero or more applications of the schemata[10]

$$\varphi(\overline{x}) \simeq \theta(\chi_1(\overline{x}), ..., \chi_m(\overline{x}))$$

and

$$\varphi(0, \overline{x}) \simeq \varphi(\overline{x})$$

$$\varphi(y + 1, \overline{x}) \simeq \chi(y, \varphi(y, \overline{x}), \overline{x}).$$

The following theorem, also with source in Kleene (1938), is known as the *s-m-n theorem* (also: parameter theorem or iteration theorem):

**Theorem 7.** *Given $m, n > 0$, there is a primitive computable one-to-one function $\mathcal{S}_n^m(e, x_1, ..., x_n)$ s.t.*

$$\varphi_{\mathcal{S}_n^m(e, x_1, ..., x_n)}(y_1, ..., y_m) \simeq \varphi_e(x_1, ..., x_n, y_1, ..., y_m).$$

For our purposes, it suffices to say that this theorem states that data can be effectively incorporated into a program, with the caveat that data can also code programs, in which case they are interpreted as subprograms. The following summary proof extracted from Odifreddi (1992) should make this clear:

*Proof.* (Informal) Suppose we have a description (an index $e$) of a partial computable function $\psi(x_1, ..., x_n, y_1, ..., y_m)$. From it, we cannot unambiguously define function $\gamma(y_1, ..., y_m)$ as

$$\gamma(y_1, ..., y_m) \simeq \psi(x_1, ..., x_n, y_1, ..., y_m)$$

[10] This definition allows for a more formal definition of partial computable function in the following way: Apply a third schema

$$\varphi(\overline{x}) \simeq \mu y R(\overline{x}, y)$$

known as minimalization schema, together with applications of the other two schemata above.

because $\gamma$ would depend on the values of $x_1, ..., x_n$. What we need instead is

$$\gamma\,(y_1, ..., y_m) \simeq \psi\,(c_{x_1}, ..., c_{x_n}, y_1, ..., y_m)$$

where the $c_{x_i}$ denote the variable $x_i$ replaced by a constant (a fixed number) $k_i$. Then, the index of $\gamma$ is $\mathcal{S}_n^m\,(e, x_1, ..., x_n)$. $\square$

With the *s-m-n* theorem at hand, we can prove the following statement:

**Theorem 8.** *(Kleene's second recursion theorem) For any partial computable function $\psi$, there exists an index e s.t., for all $x \in \mathbb{N}$:*

$$\varphi_e\,(x) \simeq \psi\,(e, x)$$

*Proof.* We let $f$ be any computable function and make $\psi\,(f\,(z), x)$. This partial computable function has an index, say, $a$. By the *s-m-n* theorem, we have

$$\psi\,(f\,(z), x) \simeq \varphi_{\mathcal{S}_1^1(a,z)}\,(x).$$

We let now $f\,(z) = \mathcal{S}_1^1\,(z, z)$, so that for appropriate $a$ we get

$$\psi\left(\mathcal{S}_1^1\,(z, z), x\right) \simeq \varphi_{\mathcal{S}_1^1(a,z)}\,(x).$$

By setting $e = \mathcal{S}_1^1\,(a, a)$ we obtain

$$\psi\,(e, x) \simeq \psi\left(\mathcal{S}_1^1\,(a, a), x\right) \simeq \varphi_{\mathcal{S}_1^1(a,a)}\,(x) \simeq \varphi_e\,(x).$$

$\square$

## 2.2 Turing's Theorem and the Halting Problem

Recall from Church's thesis (cf. Def. 2) that a function is (partial) computable iff it is effectively calculable. According to Soare (2016), A. Turing can be said to have turned this into a theorem in the following way:

**Theorem 9.** *(Turing's theorem) A function is effectively calculable (by a human being)*[11] *iff it can be computed by a Turing machine.*

The proof to this theorem can be extracted from Turing (1936). We assume that the reader is familiar with the standard definition of a Turing machine (see, e.g., Augusto, 2021) and with the fact that it can be seen as a program or an algorithm. As such, any Turing machine can be arithmetized into an index $e$, namely via Gödelization.

**Definition 10.** We let $gn : P \longrightarrow \mathbb{N}$ be a function that computes the Gödel number of Turing program $P$.[12] We let the $e$-th Turing machine $P_e$ be defined as

$$P_e = \begin{cases} P & \text{if } gn^{-1}\,(e) \downarrow = \text{some } P \\ \emptyset & \text{otherwise} \end{cases}$$

where $\emptyset$ denotes the empty program. Then, we say that $P_e$ has index $e$ and $\varphi_e$ is the $e$-th partial computable function.

[11] Our parentheses.

[12] See, e.g., Cooper (2004) for Gödelization by unique factorization of numbers into their prime divisors.

It is now easy to see that all the results above in Section 2.1 with indices can be put into relation with Turing machines. We can also get a list—an enumeration—$\{\varphi_e\}$ of Turing programs:

**Theorem 11.** *(The enumeration theorem) $\varphi_z(x)$ is a partial computable function of $x$ and $z$ s.t. for all $e$, $\varphi_e$ is the $e$-th partial computable function.*

*Proof.* We must show how we compute $\varphi_z(x)$: (1) We find $P_z$, (2) we give $P_z$ input $x$ and wait for the computation to terminate, and (3) if this is the case, i.e. if $\varphi_z(x)\downarrow$, the output is $\varphi_z(x)$. The rest of the proof follows from Def. 10. $\square$

Recall from Def. 1 above that we write $Dom(\varphi_e) = W_e$.

**Definition 12.** A set $A$ of natural numbers is *computably enumerable* (c.e.) if $A$ is the domain of some partial computable function. Let now the $e$-th c.e. set be denoted by $W_e$ s.t.

$$W_e = Dom(\varphi_e) = \{x \mid \varphi_e(x)\downarrow\}.$$

**Proposition 13.** *All computable sets are c.e., but not all c.e. sets are computable.*

*Proof.* (Idea) Post (1944) showed that a c.e. set $A$ is computable iff its complement $\overline{A} = \{x \mid x \notin A\}$ is also c.e. $\square$

**Example 14.** The set $K = \{x \mid \varphi_x(x)\downarrow\} = \{x \mid x \in W_x\}$ is c.e. In effect, $K$ is the domain of the partial computable function

$$\psi(x) = \begin{cases} x & \text{if } \varphi_x(x)\downarrow \\ \uparrow & \text{otherwise} \end{cases}$$

But $K$ is incomputable. If $K$ had an effectively calculable characteristic function, then the following function would be effectively calculable:

$$f(x) = \begin{cases} \varphi_x(x) + 1 & \text{if } x \in K \\ 0 & \text{if } x \notin K \end{cases}.$$

Then, $f(x) \neq \varphi_x$ for every $x$, which shows that $f$ cannot be computable. Indeed, let $f(x) = \varphi_x(x)$; then, we have $\varphi_x(x) = \varphi_x(x) + 1$, and $0 = 1$, which is impossible. Hence, $K$ is semi-computable but incomputable.

A Turing machine $e$ just is a Turing machine program $P_e$.

**Definition 15.** Program $P_e$ has *halting set* $W_e$. Then, the *halting problem* for the $e$-th Turing machine is *decidable* if $W_e$ is computable.

**Theorem 16.** *(The halting problem) There exists a Turing machine with an undecidable halting problem.*

*Proof.* The set $K$ is c.e. and $K = W_e$ for some $e \in \mathbb{N}$. But, as seen in Example 14, $K$ is incomputable. Since $W_e$ is incomputable, the halting problem for the Turing machine with program $P_e$ is undecidable. $\square$

It will be useful to provide an example of another proof to this theorem:

**Example 17.** We assume that there is a Turing machine $\mathscr{D}$ that solves the halting problem. $\mathscr{D}$ has two final states, $q_Y$ and $q_N$ for “Yes” and “No” answers, respectively, such that on input $(\mathscr{M}, v)$, where $\mathscr{M}$ is a Turing machine and $v$ is an input string, machine $\mathscr{D}$ ends in state $q_Y$ if $\mathscr{M}$ halts on $v$, and $\mathscr{D}$ ends in state $q_N$ if $\mathscr{M}$ does not halt on $v$. We construct a Turing machine $\mathscr{D}'$ from $\mathscr{D}$ such that $\mathscr{D}'$ halts if $\mathscr{M}$ ends in state $q_N$ and $\mathscr{D}'$ does not halt (i.e. loops forever) if $\mathscr{M}$ ends in state $q_Y$. We then construct another Turing machine $\mathscr{D}''$ from $\mathscr{D}'$ that makes a copy of $\mathscr{M}$ and behaves like $\mathscr{D}'$. We have it that $\mathscr{D}''$ with input $\mathscr{M}$ runs $\mathscr{D}'$ with input $(\mathscr{M}, \mathscr{M})$, and we reach a contradiction when we run $\mathscr{D}''$ on input $\mathscr{D}''$: If $\mathscr{D}''$ halts, then it loops for ever; if it does not halt, then it halts.

**Theorem 18.** *(Turing, 1936) There exists a Turing machine $\mathscr{U}$ that, if given input $(e, x)$ simulates the e-th Turing machine with input x, i.e.*

$$\varphi_{\mathscr{U}}(e, x) = \varphi_e(x).$$

*Proof.* Invoking Turing’s theorem, we choose $\mathscr{U}$ that computes $\varphi_z(x)$. □

**Definition 19.** $\mathscr{U}$ is the Universal Turing Machine.

**Corollary 20.** *The halting problem for the Universal Turing Machine $\mathscr{U}$ is undecidable.*

*Proof.* Let $P_e$ be as in the proof of Theorem 16. Then, by the definition of $\mathscr{U}$ in Theorem 18, we have it that $x \in W_e$ iff $\mathscr{U}$ halts on input $(e, x)$. But we know that the halting problem for $P_e$ is undecidable. □

# 3 Virus Formalizations

## 3.1 The First Formalizations

Although Kraus (1980; 2009) addresses the subject of self-reproducing computer programs in a thoroughly formal approach, namely by employing known results of computability theory such as the *s-m-n* theorem, the viral nature of such programs is rather peripheral; in effect, no mention of the infection property, the hallmark of a virus for Cohen, or of Adleman’s contagiousness and pathogenicity aspects is made in this work, and none of the many self-reproducing programs in both high-level and assembly languages he gives as examples has a (malicious) payload. The first full-fledged formalizations of computer virology were carried out by F. Cohen and his Ph.D. supervisor L. M. Adleman, who, incidentally, coined self-reproducing programs as viruses. Despite the close student-supervisor relationship, their formalizations are somehow different, even if complementary: Cohen, who firstly proved the undecidability of viruses as sets of symbol strings over a finite alphabet, based his formalization on the Turing machine, while Adleman based his on computable functions. As seen above, computable functions just are those functions that are effectively calculable by a Turing machine, according to Turing’s theorem; this establishes the bridge between Cohen’s and Adleman’s formal approaches to virology.

### 3.1.1 Cohen’s Formalization: Turing Machines and the Halting Problem

F. Cohen was the first to define explicitly in print a computer virus as “a program that can ’infect’ other programs by modifying them to include a possibly evolved copy of itself” (Cohen, 1984). In his Ph.D. dissertation (Cohen, 1986), he carried out a full-fledged formalization. As already mentioned, Cohen's virus formalization is based on an adapted definition of the Turing machine. This adaptation (see Def. 21 below), which will be supplemented with further objects, can be referred to as Cohen's Turing machine, but we see no need to see it as a machine so distinct from the usual Turing machine as to call for a novel coinage; more specifically, Cohen's is a Turing machine adapted for the performance of temporal functions.[13]

**Definition 21.** *Cohen's Turing machine* (henceforth just *Turing machine*) is a 6-tuple $\mathscr{M} = (Q, \Sigma, D, \varpi, \delta, \partial)$ where $Q = \{q_0, q_1, ..., q_k\}$ is the set of $k+1$ states with $q_0$ the initial state, $\Sigma = \{a_1, ..., a_n\}$ is the $n$-letter machine alphabet, $D = \{l, s, r\}$ is the set of the possible tape motions *left*, *stop*, or *right*, $\varpi : (Q \times \Sigma) \longrightarrow \Sigma$ is the output function, $\delta : (Q \times \Sigma) \longrightarrow Q$ is the state-transition function, and $\partial : (Q \times \Sigma) \longrightarrow D$ is the motion function.[14]

Cohen's formalization of a virus can be summarily elaborated on as follows:

**Definition 22.** Let $\mathscr{M} \in \mathcal{M}$ denote an arbitrary Turing machine and let further $\widetilde{\mathcal{M}}$ denote the non-empty set of Turing machines.[15] Let now $V$ be a set of strings over some finite machine alphabet $\Sigma$. Then, the pair $(\mathscr{M}, V)$ is a virus, specified by $(\mathscr{M}, V) \in \mathcal{V}$ where $\mathcal{V}$ denotes the set of all viruses, iff

$$(\forall \mathscr{M})\,(\forall V) \left( (\mathscr{M}, V) \in \mathcal{V} \Leftrightarrow \left( \left( V \in \widetilde{\mathcal{M}} \right) \wedge (\mathscr{M} \in \mathcal{M}) \wedge \underbrace{\left( (\forall v \in V) \left[ v \underset{\mathscr{M}}{\Longrightarrow} V \right] \right)}_{\mathbf{\Phi}} \right) \right)$$

where $\mathbf{\Phi}$ denotes that Turing machine $\mathscr{M}$ *copies* any virus $v$ into set $V$.

Clearly, in this definition $\Phi$ denotes that any virus is by definition capable of self-replication, which can be more strictly stated as follows:

**Proposition 23.** *For all $\mathscr{M} \in \mathcal{M}$ and $V = \{v\}$, we have:*

$$((\mathscr{M}, \{v\}) \in \mathcal{V}) \qquad \Rightarrow \qquad \left( v \underset{\mathscr{M}}{\Longrightarrow} v \right)$$

To prove this statement quite a long sequence of formal definitions will be required.

**Definition 24.** Let $\mathscr{M}$ be a Turing machine. We let the *tape* of $\mathscr{M}$ be the set $C = \{c_i\}_{i=0}^{\omega}$ where $c_i \in C$ denotes the $i$-th tape cell s.t. $c_0$ is the leftmost tape cell and $c_i^{\#}$ is the $i$-th empty cell. We further define the set of *steps* or *moves* of a Turing machine to be $S = \{s_j\}_{j=0}^{\omega}$ for $s_j \in S$ the $j$-th

[13] For a contrary view, see, e.g., van Zelst (2008). This author sees Cohen's variations on the Turing machine as actually constructing a different automaton, which he coins *Cohen machine*. As is well-known, no variations of the Turing machine alter its computing power, but new constructions such as the Cohen machine may in fact provide a diminished or an increased computational power. The problem here is whether the Cohen machine is in fact Cohen's Turing machine.

[14] More strictly, Cohen's Turing machine is the 5 tuple $\mathscr{M} = (Q, \Sigma, \varpi, \delta, \partial)$ to which we add $D$.

[15] The set $\widetilde{\mathcal{M}}$ s.t. $\left| \widetilde{\mathcal{M}} \right| \neq \emptyset$ is formally defined as

$$(\forall \mathscr{M} \in \mathcal{M})\,(\forall V) \left[ V \in \widetilde{\mathcal{M}} \Leftrightarrow \left( \exists v \in V \wedge \forall v \in V \left( v \in \widehat{\mathscr{M}} \right) \right) \right]$$

where $\mathcal{M}$ is the countable set of all the Turing machines and $\widehat{\mathscr{M}}$ denotes the program of Turing machine $\mathscr{M}$.

step taken by $\mathscr{M}$ and s.t. $s_1$ is the first step taken by $\mathscr{M}$. We now have the definition of a Turing machine as an 8-tuple $\mathscr{M} = (Q, \Sigma, D, \varpi, \delta, \partial, C, S)$. Let now the notion of time *instant*, denoted by $t$ and s.t. $t'$ is the successor instant of $t$ if $t' > t$, coincide with the notion of *step* or *move*. The *temporal functions* performed by $\mathscr{M}$ are given as $\sigma : S \longrightarrow Q$, $\zeta : (S \times C) \longrightarrow \Sigma$, and $\varrho : S \longrightarrow C$. Turing machine $\mathscr{M}$ halts at instant $t$ iff

$$(\exists t)\,(\forall t' > t)\,[\sigma(t) = \sigma(t')]$$

$$(\exists t, t')\,(\forall i \in \mathbb{N})\,[\zeta(t, c_i) = \zeta(t', c_i)]$$

and

$$(\exists t, t')\,[\varrho(t) = \varrho(t')].$$

With the function triple $(\sigma, \zeta, \varrho)$ we define the *history* of $\mathscr{M}$ at time $t$ as

$$H_{\mathscr{M}}(t) = \sigma(t), \zeta(t, c), \varrho(t)$$

and s.t.

$$\mathcal{H}_{\mathscr{M}} = \bigcup_{i=0}^{k} H_{\mathscr{M}}(t_i)$$

where $H_{\mathscr{M}}(t_0)$ is the initial state of $\mathscr{M}$, is the complete history—i.e. the *computation*—of $\mathscr{M}$.

Clearly, a Turing machine $\mathscr{M}$ has a computation iff at a given time $t$ machine $\mathscr{M}$ halts at some state $q_i \in Q$. This requires a finite set $T = \{t_0, t_1, ..., t_m\}$ of $m + 1$ time instants s.t. $t_0$ is the initial time instant.

**Definition 25.** Given a Turing machine $\mathscr{M}$, the function $halt_{\mathscr{M}} : T \longrightarrow Q$, where $T$ is a set of time instants and $Q$ denotes the state set of Turing machine $\mathscr{M}$, is called the *halting function* for $\mathscr{M}$.

Recall now that “$\Sigma^*$” for $\Sigma$ an alphabet denotes all the strings, including the empty one, that can be built over $\Sigma$.

**Definition 26.** A *Turing machine program* is a finite sequence of letters from $\Sigma$, called a *string*, constructed as

$$(\mathbf{\Psi}) \qquad \left(\zeta(t, c_j), ..., \zeta\left(t, c_{j+|v|-1}\right)\right) = v$$

if

$$(\forall \mathscr{M} \in \mathcal{M})\,(\forall v)\,(\forall i \in \mathbb{N})\left[v \in \widehat{\mathscr{M}} \Leftrightarrow v \in \Sigma^*\right].$$

Then, we define $\mathbf{\Phi}$ (cf. Def. 22) as follows:

**Definition 27.**

$$\mathbf{\Phi} := (\forall v \in V)\,(\forall H_{\mathscr{M}})\left[(\forall t)\,(\forall j)\left[\underbrace{(\varrho(t) = c_j)}_{\varphi_1} \wedge \underbrace{(\sigma(t) = \sigma(q_0))}_{\varphi_2} \wedge \mathbf{\Psi}\right]\right] \Rightarrow$$

$$((\exists v' \in V)\,(\exists t' > t)\,(\exists j')\left[\underbrace{((j' + |v'|) \leq j) \vee ((j + |v|) \leq j')}_{\varphi_3} \wedge \mathbf{\Psi}'\right] \wedge$$

$$\underbrace{(\exists t'')\,(t < t'' < t')\,[\varrho\,(t'') \in j', ..., j' + |v'| - 1]}_{\varphi_4})$$

where $\mathbf{\Psi}$ is as in Definition 26 above and $\mathbf{\Psi}'$ is the string $\zeta\,(t', c_{j'}), ..., \zeta\,(t', c_{j'+|v'|-1}) = v'$, and we have the following for $\varphi_1$ through $\varphi_4$:

$\varphi_1$ : the tape head is in front of cell $j$ at time $t$;

$\varphi_2$ : $\mathscr{M}$ is in the initial state at time $t$;

$\varphi_3$ : virus $v' \in V$ is at place $j'$ far enough away from $v$;

$\varphi_4$ : at some time $t''$ between $t$ and $t'$, $v'$ is written by $\mathscr{M}$.

With all the above, we get Cohen's formal definition of a virus as follows:

**Definition 28.** Let $\mathscr{M}$ denote a Turing machine as defined above and let us identify a Turing machine $\mathscr{M}$ with its program s.t. $\widehat{\mathscr{M}} = \mathscr{M}$. A computer virus, denoted by $v \in V$, is defined as:

$$(\forall \mathscr{M})\,(\forall V)\left[(\mathscr{M}, V) \in \mathcal{V} \Leftrightarrow \left(V \in \widetilde{\mathcal{M}}\right) \wedge (\mathscr{M} \in \mathcal{M}) \wedge \mathbf{\Phi}\right]$$

The crown of this formalization can be summarized in the following result:

**Theorem 29.** *For $\mathscr{D} \in \mathcal{M}$ an arbitrary Turing machine, the following holds:*

$$(\not\exists \mathscr{D})\,(\exists t)\,(\exists q_i)\,(\exists V)\,(\forall \mathscr{M})\,[(halt_{\mathscr{D}}\,(t) = q_i) \Leftrightarrow ((\mathscr{M}, V) \in \mathcal{V})]$$

*Proof.* (Informal) We consider an arbitrary Turing machine $\mathscr{M}'$ and a tape sequence $V'$ from which we generate a machine $\mathscr{M}$ and a sequence $V$ s.t. $\mathscr{M}$ (i) copies $V'$ from inside of $V$, (ii) simulates the computation of $\mathscr{M}'$ on $V'$, and (iii) replicates $V$ if $V'$ halts on $\mathscr{M}'$. Hence, $V$ replicates itself iff $V'$ halts on $\mathscr{M}'$, but we know that the halting problem is undecidable. $\square$

The formal proof is by reduction from the halting problem. This formalizes the *undecidability of viral detection*. Taking this in a practical sense, we have it that “a program that precisely discerns a virus from any other program by examining its appearance is infeasible” (Cohen, 1986).

### 3.1.2 Adleman's Formalization: An Abstract Theory of Computer Viruses

As already mentioned, L. Adleman founds his formalization of viruses on computable function theory. The notation that captures Adleman's (1990) formalization is settled as follows:[16]

1. $S$ denotes the set of all finite sequences of natural numbers;

2. $e$ denotes a computable injective function from $S \times S$ onto $\mathbb{N}$ with computable inverse;

3. $\forall s, t \in S, \langle s, t \rangle$ denotes $e\,(s, t)$;

4. $\forall f$ s.t. $f : \mathbb{N} \longrightarrow \mathbb{N}$ and $f$ is partial, and $\forall s, t \in S$, $f\,(s, t)$ denotes $f\,(\langle s, t \rangle)$

5. $e'$ denotes a computable injective function from $\mathbb{N} \times \mathbb{N}$ onto $\mathbb{N}$ with computable inverse s.t. $\forall i, j \in \mathbb{N}, e'\,(i, j) \geq i$;

6. $\forall i, j \in \mathbb{N}, \langle i, j \rangle$ denotes $e'\,(i, j)$;

[16] Adleman (1990) was first presented in 1988, in CRYPTO'88.

7. $\forall f$ s.t. $f : \mathbb{N} \longrightarrow \mathbb{N}$ and $f$ is partial, and $\forall i, j \in \mathbb{N}$, $f(i,j)$ denotes $f(\langle i,j \rangle)$;

8. $\forall f$ s.t. $f : \mathbb{N} \longrightarrow \mathbb{N}$ and $f$ is partial, and $\forall n \in \mathbb{N}$, we write $f(n) \downarrow$ iff $f(n)$ is defined, and $f(n) \uparrow$ otherwise.

**Definition 30.** For all partial functions $f, g : \mathbb{N} \longrightarrow \mathbb{N}$ and for all $s, t \in S$, $f(s,t) = g(s,t)$ iff (i) $f(s,t) \uparrow$ and $g(s,t) \uparrow$ or (ii) $f(s,t) \downarrow$ and $g(s,t) \downarrow$ and $f(s,t) = g(s,t)$.

The following definition introduces the core symbol “$\overset{h}{\sim}$”, where $h : \mathbb{N} \longrightarrow \mathbb{N}$ is a partial function, in Adleman's notation:

**Definition 31.** For all $z, z' \in \mathbb{N}$, all $p, p' \in S$ and all $q = (q_1, ..., q_z)$ and $q' = (q'_1, ..., q'_{z'})$ of $S$, for all partial functions $h : \mathbb{N} \longrightarrow \mathbb{N}$, $\langle p, q \rangle$ and $\langle p', q' \rangle$ are said to be equivalent w.r.t. $h$, a property denoted by $\langle p, q \rangle \overset{h}{\sim} \langle p', q' \rangle$, iff the following conditions are satisfied: (i) $z = z'$, (ii) $p = p'$, (iii) there is a natural number $i$ with $1 \leq i \leq z$ s.t. $q_i \neq q'_i$, and (iv) for $i = 1, ..., z$, either $q_i = q'_i$ or $h(q_i) \downarrow$ and $h(q_i) = q'_i$.

And the core symbol “$\overset{h}{\cong}$” in introduced next:

**Definition 32.** For all partial functions $f, g, h : \mathbb{N} \longrightarrow \mathbb{N}$ and for all $s, t \in S$:

1. $f$ is said to be $h$-equivalent in the weak sense (or equivalent w.r.t. $h$ in the weak sense), written $f(s,t) \overset{h}{\sim} g(s,t)$, iff $f(s,t) \downarrow$ and $g(s,t) \downarrow$ and $f(s,t) = g(s,t)$.

2. $f$ is said to be $h$-equivalent in the strong sense (or equivalent w.r.t. $h$ in the strong sense), written $f(s,t) \overset{h}{\cong} g(s,t)$, iff $f(s,t) = g(s,t)$ or $f(s,t) \overset{h}{\sim} g(s,t)$.

With the definitions above, Adleman is ready to give a formal definition of a virus as follows:

**Definition 33.** For all Gödel numberings of the partial computable functions $\{\varphi_i\}$, a total computable function $v$ is a *virus* w.r.t. $\{\varphi_i\}$ iff for all $d, p \in S$, either

$$(\spadesuit) \qquad \forall i, j \in \mathbb{N} \left( \varphi_{v(i)}(d,p) = \varphi_{v(j)}(d,p) \right)$$

or

$$(\heartsuit) \qquad \forall j \in \mathbb{N} \left( \varphi_j(d,p) \overset{v}{\cong} \varphi_{v(j)}(d,p) \right).$$

In the above definition, note that $d$ denotes *data* (information not susceptible to infection) and $p$ does so for *programs* (information susceptible to infection). Thus, we are dealing with partial functions whose arguments are data and programs, which formally are sequences of natural numbers.[17] The practical meaning of this argument is that now data is considered together with programs as all the *accessible* information; hence, whatever operation is undergone by a program it is also undergone by the input data. In the terms of virology, we have it that both programs and data can be infected, so that we can speak of *process infection* rather than just *program infection*.

The core of Adleman's formalization resides in the following with respect to an infected program:

1. For every program, there is an “infected” form thereof. Thus, we can think of a virus as a map from programs to (“infected”) programs.

[17] Recall that data and programs can be uniquely defined via an arithmetization process, such as the Gödel number.

2. The input for an infected program is all the “accessible” information (e.g., the user’s input, the system’s clock, files containing data or programs) and each infected program on each input makes one of three choices: It injures, infects, or imitates.

Adleman sees ♠ as *injury* and ♡ as *infection* or *imitation*. We begin by the latter, because there is no viral injury unless there first is viral infection, which is formalized via the application of Kleene’s fixed-point theorem (cf. Theorem 5) adapted to Adleman’s notation, namely employing what he calls $v$-equivalence in the strong sense (cf. Def. 32.2). Importantly, in ♡ we must read

$$(\clubsuit) \qquad i = v(j)$$

as “$v$ is an injective function.” The interesting aspect in this application is that Adleman sees it as originating either an infection or just an imitation, it being the case that he defines imitation to be neither injury nor infection. Intuitively, imitation is the case when no programs are available for infection: For instance, target programs might all be already infected, or the virus was inserted in the wrong environment, where it behaves in a wholly innocuous way. But in either case, there is a self-copy of the infected program, regardless of whether it is actually an infection or just an imitation.

The typical damage caused by an infected program—the payload—is thus for Adleman what he calls injury. We have for any partial computable functions $\varphi_i(d,p)$ and $\varphi_j(d,p)$ that programs $i,j$ are modified by the total computable function $v$, so that $\varphi_{v(i)}(d,p) = \varphi_{v(j)}(d,p)$ for all $i,j \in \mathbb{N}$. In other words, and as Adleman puts it, programs $i,j$ “ignore the ’intended’ task and compute some other function.” Hence, any infected program causes an injury that is independent of the running program and is solely dependent on the virus itself.

Let us now formally define two further conditions that are left unnamed:

$$\blacktriangle \qquad \exists d,p \in S \left( \varphi_j(d,p) \overset{v}{\not\cong} \varphi_i(d,p) \right)$$

$$\blacktriangledown \qquad \exists d,p \in S \left( \varphi_j(d,p) \overset{v}{\sim} \varphi_i(d,p) \right)$$

These two conditions together with ♣ allow for the definition of two viral properties.

**Definition 34.** For all Gödel numberings of the partial recursive functions $\{\varphi_i\}$, for all viruses $v$ with respect to $\{\varphi_i\}$, and for all $i,j \in \mathbb{N}$:

(*a*) $i$ is *pathogenic w.r.t. $v$ and $j$* iff both ♣ and ▲ are satisfied.

(*b*) $i$ is *contagious w.r.t. $v$ and $j$* iff both ♣ and ▼ are satisfied.

The remaining viral properties according to Cohen are defined from these as follows:

**Definition 35.** For all Gödel numberings of the partial recursive functions $\{\varphi_i\}$, for all viruses $v$ with respect to $\{\varphi_i\}$, and for all $i,j \in \mathbb{N}$:[18]

(*c*) $i$ is *benignant w.r.t. $v$ and $j$* iff ♣, not-*a*, and not-*b* are satisfied.

(*d*) $i$ is a *Trojan horse w.r.t. $v$ and $j$* iff ♣, *a*, and not-*b* are satisfied.

(*e*) $i$ is a *carrier w.r.t. $v$ and $j$* iff ♣, not-*a*, and *b* are satisfied.

(*f*) $i$ is *virulent w.r.t. $v$ and $j$* iff ♣, *a*, and *b* are satisfied.

[18] Read “not-*a*” and “not-*b*” respectively as “not pathogenic” and “not contagious.”

Table 1: Adleman's viral typology.

| **Virus Type / Set** | $a$ | not-$a$ | $b$ | not-$b$ |
|---|---|---|---|---|
| Benign / $V_B$ | | $\forall j \in \mathbb{N}$ | | $\forall j \in \mathbb{N}$ |
| Epeian / $V_E$ | $\exists j \in \mathbb{N}$ | | | $\forall j \in \mathbb{N}$ |
| Disseminating / $V_D$ | | $\forall j \in \mathbb{N}$ | $\exists j \in \mathbb{N}$ | |
| Malicious / $V_M$ | $\exists j \in \mathbb{N}$ | | $\exists j \in \mathbb{N}$ | |

This definition based on the viral properties of *pathogenicity* and *contagiousness* allows for a fourfold viral typology:

**Definition 36.** For all Gödel numberings of the partial recursive functions $\{\varphi_i\}$, for all viruses $v$ with respect to $\{\varphi_i\}$, $v$ is a virus of type $X$ iff the conditions in Table 1 are satisfied for $v(j)$ w.r.t. $v$ and $j$.[19]

**Example 37.** For instance, $v$ is a benign virus iff both

$$\forall j \in \mathbb{N}\,[v(j) \text{ is not pathogenic w.r.t. } v \text{ and } j]$$

and

$$\forall j \in \mathbb{N}\,[v(j) \text{ is not contagious w.r.t. } v \text{ and } j].$$

Clearly, malicious viruses are the ones that represent the greatest danger, as they are both pathogenic and contagious, with the remaining types being either innocuous, mildly dangerous, or even beneficial, as in the case of disseminating viruses that actually reduce the size of programs. In functional terms, benign viruses correspond to the identity function or padding functions (cf. Padding lemma) and Epeian viruses are in part constant functions, all functions that Adleman sees as “degenerate.” For this reason, he proposes the following formal definition of the set of viruses:[20]

**Definition 38.** We let $V = \{i \,|\, \varphi_i \text{ is a virus}\}$. Then, we have:

$$V = ((V_D \cup V_M) \diagdown (V_B \cup V_E))$$

The exclusion of $V_B$ and $V_E$ from set $V$ is accounted for by Adleman's seeing contagiousness (condition $b$ in Def. 34) as a necessary property of computer viruses.

## 3.2 Recent Formal Virology: The Formalization of Viral Propagation

### 3.2.1 Adleman Functions

Taking the lead of Filiol (2005), three virologists at Loria, France, engaged in a formal approach to virology that not only preserves much of the groundbreaking work by F. Cohen and L. Adleman, but also solves some loose ends that these virologists left. Most importantly, neither Cohen's nor Adleman's formalizations adequately address the issue of viral *propagation*. To be sure, Cohen's largest viral set entails implicitly that a virus propagates, but that is so for evolving viruses, and Adleman's formal conception of contagiousness employs the recursion theorem to formalize self-replication, and this can be generalized in the sense of propagation. These authors at Loria managed to formalize propagation in a more adequate way, as we aim to show in this Subsubsection.

[19] Cf. Def. 34 for the $a$ and $b$ conditions.

[20] The second part of this definition is formulated as Remark 2 in Adleman (1990).

Our interest here falls on Bonfante et al. (2005a-b). In the formalization below of Bonfante et al. (2005a-b), a domain $\mathscr{D}$ is presupposed for all objects that can be a set of words over some fixed alphabet $\Sigma$, a set $S \subseteq \mathbb{N}$, or even a free algebra. The authors call $\mathscr{D}$ the *domain of computation*. For the sake of simplicity, we henceforth omit that $x \in \mathscr{D}$ for any given object $x$.

Bonfante et al. (2005a) formally elaborates on viral propagation in the following way.

**Definition 39.** Let $r$ be a program and $\overline{p} = (p_1, ..., p_n)$ be a program structure. Let further

$$\delta\,(r, \overline{p}) = (r \cdot p_1, ..., r \cdot p_n)\,.$$

Then, the function $\delta : (r \times \overline{p}) \longrightarrow (r \cdot p_i)$ for all $i = 1, ..., n$, is said to *propagate* $r$ over $\overline{p}$.

**Proposition 40.** *There is a partial function $\mathcal{B}$ over $r$ and $\overline{p}$ s.t.*

$$\varphi_{\mathcal{B}(r,\overline{p})}\,(y) = (r \cdot p_1, ..., r \cdot p_n)\,.$$

*Proof.* Clearly, $\delta$ is a computable function; then there is an $e$ s.t.

$$(\bigstar) \qquad \varphi_{\mathcal{S}^1_n(e,x_1,...,x_n)} \simeq \delta\,(r, \overline{p})$$

We now make $\mathcal{B}\,(r, \overline{p}) := \mathcal{S}^1_n\,(e, x_1, ..., x_n)$. Then, by the definition of $\mathcal{B}$, we have

$$\varphi_{\mathcal{B}(r,\overline{p})}\,(y) \simeq \varphi_{\mathcal{S}^1_n(e,x_1,...,x_n)}\,(y)\,.$$

By the *s-m-n* theorem, we get $\varphi_e\,(r, \overline{p}, y)$, and by $\bigstar$ we have

$$\varphi_{\mathcal{B}(r,\overline{p})}\,(y) = (r \cdot p_1, ..., r \cdot p_n)\,.$$

$\square$

Obviously, we can extend input $y$ to $\overline{y} = (y_1, ..., y_m)$. Intuitively, the program $\mathcal{B}\,(r, \overline{p})$ spreads $r$ over $\overline{p}$ by employing the mechanism provided by function $\delta$, whose output, however, is independent of any input $x$. This entails that $\mathcal{B}\,(r, \overline{p})$ as defined in the proof above (i.e. $\mathcal{B}\,(r, \overline{p}) := \mathcal{S}^1_n\,(e, x_1, ..., x_n)$) is the specialization of the program with index $e$ to code $r$ and the program structure $\overline{p}$, which is concretized in the substitution of variables $x_1, ..., x_n$ by the constants $p_1, ..., p_n$ as $p_{x_1}, ..., p_{x_n}$ (cf. proof of Theorem 7).

**Definition 41.** A semi-computable function $\mathcal{B}$ over $r$ and $\overline{p}$ is called a *propagation function*.

We now define a virus w.r.t. to this definition in the following way:

**Definition 42.** Given function $\mathcal{B}$, a program $v$, and a program structure $\overline{p}$, a *virus* w.r.t. $\mathcal{B}$ is defined as $\varphi_v\,(\overline{p}, y) \simeq \varphi_{\mathcal{B}(v,\overline{p})}\,(y)$. Then, $\mathcal{B}$ is called the propagation function of virus $v$ and $\mathcal{B}\,(v, \overline{p})$ is the infected form of $\overline{p}$ w.r.t. virus $v$. This allows for the definition of a viral set as, for all $\overline{p}$ and $y$:

$$V_{\mathcal{B}} = \left\{ v \,|\, \varphi_{\mathcal{B}(v,\overline{p})}\,(y) \simeq \varphi_v\,(\overline{p}, y) \right\}$$

Recall from the proof of Theorem 7 that data can code programs. Thus, by invoking the *s-m-n* theorem we are claiming that $\overline{p}$ is a subprogram of $\mathcal{B}(v, \overline{p})$.

In Bonfante et al. (2005b), function $\mathcal{B}$ is seen *also* as a flaw in the programming environment, namely the vulnerability without which virus $v$ would not be able to propagate in the system. This leads the authors to seeing $\varphi$ as a programming language rather than a partial computable function *strictu sensu*. In practice, this entails—formally via the *s-m-n* theorem—that this vulnerability must be taken as inherent to any programming language.

By employing the formalism developed above, Bonfante et al. (2005b) “replicates” Adleman’s three viral actions in the following way where $\overline{p}, \overline{q}$ denote a unary or an $n$-tuple:

**Definition 43.** A total computable function $\mathcal{A}$ is said to be an *A-viral function* (*a virus in the sense of Adleman*) if the following properties hold:

$$\text{(Injury)} \qquad \forall \overline{p}, \overline{q} \left( \varphi_{\mathcal{A}(\overline{p})}(x) \simeq \varphi_{\mathcal{A}(\overline{q})}(x) \right)$$

$$\text{(Infection)} \qquad \forall \overline{p}, \overline{q} \left( \varphi_{\mathcal{A}(\overline{p})}(x) \simeq \mathcal{A}(\varphi_{\overline{p}}(x)) \right)$$

$$\text{(Imitation)} \qquad \forall \overline{p}, \overline{q} \left( \varphi_{\mathcal{A}(\overline{p})}(x) \simeq \varphi_{\overline{p}}(x) \right)$$

According to Bonfante et al. (2005b), their translation of Adleman’s formalization expresses the behavior of viral injury as the execution of some viral functions independently from the infected program,[21] of viral infection as a rewriting of any part of $\varphi_{\overline{p}}(x)$ according to $\mathcal{A}$, and viral imitation as a mimic of $\varphi_{\overline{p}}(x)$. This retaking of Adleman’s formal theory of viruses has the merit of clearly distinguishing between infection and imitation, viral actions that in Adleman’s formalization were geminated in a potentially confusing way.

As stated in the beginning of this Subsubsection, our interest in Bonfante et al.’s (2005a-b) approach falls mainly on their formalization of viral propagation. In effect, this aspect of their work comes to a conclusion with the following result:

**Theorem 44.** *For $\mathcal{A}$ an A-virus, there is a virus that performs the same actions as $\mathcal{A}$.*

*Proof.* We let $\varphi_e \simeq \mathcal{A}$. Then, there is a partial computable function $A$ s.t. $A(x, y, z) \simeq \varphi_{\varphi_x(y)}(z)$. Setting $\varphi_e \simeq \overline{q}$ and making $v \simeq \mathcal{S}(\overline{q}, e)$, we have:

$$\varphi_{\mathcal{A}(\overline{p})}(x) \simeq \varphi_{\varphi_e(\overline{p})}(x) \simeq A(e, \overline{p}, x) \simeq \varphi_{\overline{q}}(e, \overline{p}, x) \simeq \varphi_{\mathcal{S}(\overline{q}, e)}(\overline{p}, x) \simeq \varphi_v(\overline{p}, x)$$

$\square$

**Corollary 45.** $\mathcal{B}(v, \overline{p}) \simeq \mathcal{A}(\overline{p})$.

Intuitively put, an A-virus $\mathcal{A}$ is a viral function $\varphi_v$ that when applied over a program structure $\overline{p}$ behaves as a virus $v$ does over the same structure. The caveat here is that we have to read $\overline{p}$ in $\mathcal{A}(\overline{p})$ as a unary tuple, i.e. $\mathcal{A}(p)$ s.t. we have $\mathcal{A}(p) = \overline{p}$ for $\overline{p} = (p_1, ..., p_n)$ where $p_1 = ... = p_n$. In other words, an A-virus is a self-replicating function that when applied over a program $p$ just propagates program $p$ itself. This allows for the definition of an A-viral set as, for all $\overline{p}$ and $y$:

$$V_{\mathcal{A}} = \left\{ \overline{p} \mid \varphi_{\mathcal{A}(\overline{p})}(y) \simeq \varphi_v(\overline{p}, y) \right\}$$

In a formal account, we have it that an A-virus $\mathcal{A}$ just is the identity function $f(x) = x$, as in Kleene’s fixed-point theorem (cf. Theorems 3 and 5).

[21] See Gladychev (2019) for a critical view on this particular aspect.

### 3.2.2 Abstract Viral Structures

Gladychev (2019) “revisited” what he calls the abstract theory of computer viruses with the aim of producing a formal viral typology based on abstract viral structures, which allow for a formal classification of viruses independently of their implementation; we call them $\mathscr{V}$*-structures*, where $\mathscr{V}$ is a set of five elements shared by most viruses (see below). The motivation for this work is Bonfante et al.'s (2005a-b) propagation vector $\mathcal{B}(v, \overline{p})$ reviewed above and with respect to which Gladychev takes issue. In effect, Gladychev's work is presented as an alternative formalization of viral propagation.

In order to proceed to an abstract description of computer viruses Gladychev fixes a domain $\mathscr{D}$ that is the set of all words—sequences of symbols—over some fixed alphabet $\Sigma$. This domain comprises both instructions and data files s.t. we have $\mathscr{D} = I \uplus D$, where $I$ is the set of instructions and $D$ is the set of data files, and $\uplus$ denotes disjoint set union.

**Definition 46.** We let $\varphi_x$ denote the partial computable function from $\mathscr{D}$ to $\mathscr{D}$ defined as:

$$\varphi_x := \begin{cases} \downarrow & \text{if } x \in I \\ \uparrow & \text{otherwise} \end{cases}$$

In other words, and employing the terminology above in Section 2, $\varphi_x$ denotes the partial computable function $\varphi$ computed by the program with index $x$.

**Definition 47.** Let now there be given a function $f : \mathscr{D}^n \longrightarrow \mathscr{D}$ s.t. for any input $\langle x_1, ..., x_n \rangle$ we have for $i \in \{1, ..., n\}$:

$$f\left(\langle x_1, ..., x_n \rangle\right) := \underbrace{\left[\langle x_1, ..., x_n \rangle \overset{r}{\hookleftarrow} f\left(\underline{x_i}\right)\right]}_{R1}$$

$R1$ is a *selection rule* that selects one or more elements from the $n$-tuple $\langle x_1, ..., x_n \rangle$.

For the sake of simplicity, we henceforth write $\mathsf{x}$ for $\langle x_1, x_2 ..., x_n \rangle$.

**Example 48.** Consider the $n$-tuple $\mathsf{x}$ and let the given selection rule be $\left[\mathsf{x} \overset{r}{\hookleftarrow} f\left(\underline{x_1}\right)\right]$. Then, $f(\mathsf{x}) = f\left(\langle f(x_1), x_2 ..., x_n \rangle\right)$.

**Definition 49.** Let $R2$ be the rule $\left[\mathsf{x} \overset{r}{\hookleftarrow} f\left(\mathbf{x}, \underline{x_i}\right)\right]$ instructing that $x_i$ in $\mathsf{x}$ is to be replaced by $\mathbf{x}$. Then, $R2$ is an *encoding rule*.

For any $n$-tuple $\mathsf{x}$ an encoding rule is typically of the form $\left[\mathsf{x} \overset{r}{\hookleftarrow} f\left(\mathbf{x}, \underline{x_i}, \underline{x_j}, ..., \underline{x_k}\right)\right]$ for $k \leq n$, denoting that $x_i$ through $x_k$ are to be replaced, in order, by $\mathbf{x}$. This can clearly be simplified by making $S(\mathsf{x}) = \left\{\underline{x_i}, \underline{x_j}, ..., \underline{x_k}\right\}$, $S(\mathsf{x}) \subseteq \mathsf{x}$ denotes the set of elements of the $n$-tuple $\mathsf{x}$ that are selected for encoding by a selection function $S : \mathscr{D} \longrightarrow \mathscr{D}$, s.t. we now write $\left[\mathsf{x} \overset{r}{\hookleftarrow} f(\mathbf{x}, S(\mathsf{x}))\right]$.

**Example 50.** Consider the $n$-tuple $\mathsf{x}$ and let the given encoding rule be $\left[\mathsf{x} \overset{r}{\hookleftarrow} f(\mathbf{x}, S(\mathsf{x}))\right]$ for $S(\mathsf{x}) = \left\{\underline{x_1}, \underline{x_2}\right\}$. Then, the application of the encoding rule gives

$$f(\mathsf{x}) = f\left(\langle f(\mathbf{x}, x_1), f(\mathbf{x}, x_2), ..., x_n \rangle\right)$$

s.t. $f(\mathbf{x}, x_1) = (x_1 \mapsto \mathbf{x})$ and $(x_2 \mapsto \mathbf{x})$, where the symbol “$\mapsto$” denotes replacement.

**Definition 51.** Let the $n$-tuple $\mathsf{x}$ be given. A rule $R3$ of the form $\left[\mathsf{x} \overset{a}{\hookleftarrow} f\left(S\left(\mathsf{x}\right)\right)\right]$ is an *addition rule*.

Given an addition rule, an element $f\left(\mathbf{x}\right)$ is added at some position within the $n$-tuple $\mathsf{x}$. The formalization above for the rule of encoding holds for the rule of addition by substituting $\overset{a}{\hookleftarrow}$ for $\overset{r}{\hookleftarrow}$.

From the triple of viral behaviors first defined by Adleman, to wit, injury, infection, and imitation (cf. Subsubsection 3.1.2), Gladychev formalizes solely infection, which corresponds to viral propagation.

**Definition 52.** Let now $\mathsf{p} = \langle p_1, ..., p_m \rangle$ and $\mathsf{d} = \langle d_1, ..., d_n \rangle$ be an encoded tuple of programs and data files, respectively s.t. $\langle \mathsf{d}, \mathsf{p} \rangle = \langle d_1, ..., d_n, p_1, ..., p_m \rangle$. Let further $v$ denote a virus and $\mathcal{I}$ denote the set of system environments for which a virus will perform its infectious behavior s.t. we have $\beta_{\mathcal{I}}\left(v, \mathsf{p}, \mathsf{d}\right)$ returns the environment over which $v$ will operate. Then, the *infectious behavior* of $v$ is defined as:

$$\varphi_v\left(\mathsf{p}, \mathsf{d}\right) = \begin{cases} \beta_{\mathcal{I}}\left(v, \mathsf{p}, \mathsf{d}\right) & \text{if } \langle \mathsf{p}, \mathsf{d} \rangle \in \mathcal{I} \\ \text{not infectious} & \text{otherwise} \end{cases}$$

Intuitively, $\mathcal{I}$ denotes the infection condition, and “not infectious” denotes that the viral behavior can be either injury or imitation. If $\beta_{\mathcal{I}}$ is a partial computable function, then the definition above is constructed by employing Kleene’s second recursion theorem as $\left[\varphi_x\left(\mathsf{p}, \mathsf{d}\right) \simeq f\left(x, \mathsf{p}, \mathsf{d}\right)\right] = \beta_{\mathcal{I}}\left(x, \mathsf{p}, \mathsf{d}\right)$ if $\langle \mathsf{p}, \mathsf{d} \rangle \in \mathcal{I}$ (and non-infectious otherwise). Importantly, we write $\beta_{\mathcal{I}}\left(...\right)$ to indicate that besides a system environment, which is always in the argument of $\beta_{\mathcal{I}}$, functions and even sets can be additional objects in this argument; in any case, in $\beta_{\mathcal{I}}\left(...\right) = \langle ... \rangle$, the right side of the equality makes it clear what the domain of $\beta_{\mathcal{I}}$ is.

A feature that according to the author of the work we have at hand makes this an alternative formalization with respect to the one undertaken at Loria by Bonfante and colleagues is the segregation of a given virus and its infected forms.

**Definition 53.** Let $\widehat{i}$ denote an infected form. Then, $\varphi_{\widehat{i}}$ denotes the infectious behavior of $\widehat{i}$.

We can make this definition more precise with respect to a given program as follows: Let $\widehat{i}\left(p\right)$ denote the infected form of a program $p$. Then, $\varphi_{\widehat{i}(p)}$ denotes the infectious behavior of the infected program $\widehat{i}\left(p\right)$.

*Claim* 54. Let $\mathscr{V} = \left\{\beta_{\mathcal{I}}, \mathcal{I}, S, \widehat{i}, \varphi_{\widehat{i}}\right\}$ be the set of elements that are shared by most viruses. Then, a viral typology can be constructed from $\mathscr{V}$ with perhaps additional elements.

We shall refer to these constructions based on $\mathscr{V}$ as $\mathscr{V}$*-structures*.

**Example 55.** We consider the overwriting virus shown in Figure 2 above. Its $\mathscr{V}$-structure is as follows:

$\forall j, \mathsf{d}, \mathsf{p} \in \mathscr{D}\left(\beta_{\mathcal{I}}\left(...\right) = \left\langle \mathsf{d}, \left[\mathsf{p} \overset{r}{\hookleftarrow} \widehat{i}\left(S\left(\mathsf{p}\right)\right)\right]\right\rangle\right) :$

$$\widehat{i}\left(j\right) \simeq v \text{ s.t. } \varphi_{\widehat{i}(j)}\left(\mathsf{d}, \mathsf{p}\right) \simeq \varphi_v\left(\mathsf{d}, \mathsf{p}\right)$$

This example requires no additional element other than those in $\mathscr{V}$. An example with supplementary elements is as follows:

**Example 56.** In Subsection 1.2 above we briefly described the behavior of a companion virus. As stated there, this virus does not modify the host program, and the difficulty in formalizing it lies in capturing the fact that the infected form is spread over two files, the viral copy and the target program (see Fig. 3). We let $\iota(x) = x$, i.e. $\iota$ is the identity function. We further let $h(j, \mathsf{d}, \mathsf{p})$ be the identifier value returned by a partial computable function $h$ s.t., although $h(j, \mathsf{d}, \mathsf{p})$ cannot be directly used to reconstruct $j$, the property that makes it so that a single file program cannot satisfy the equations describing a companion virus, it can be used to reconstruct $j$ in conjunction with a system environment that contains $j$. We also let $\pi$ be the program s.t. $\varphi_\pi$ is the partial computable function $\{h(j, \mathsf{d}, \mathsf{p}), \langle \mathsf{d}, \mathsf{p} \rangle\} \longrightarrow j$ if $j \in \langle \mathsf{d}, \mathsf{p} \rangle$. Finally, we let $\delta$ be a general concatenation function that combines two sequences of symbols (possibly by adding symbols). The $\mathscr{V}$-structure for a companion virus is then as follows:

$$\forall j, \mathsf{d}, \mathsf{p} \in \mathscr{D} \left( \beta_{\mathcal{I}}(...) = \left\langle \mathsf{d}, \left[ \left[ \mathsf{p} \overset{a}{\leftarrow} \iota(S(\mathsf{p})) \right] \overset{r}{\leftarrow} \widehat{i}(S(\mathsf{p})) \right] \right\rangle \right) :$$

$$\widehat{i}(j) \simeq \delta \left( \pi, h \left( j, \mathsf{d}, \mathsf{p} \overset{a}{\leftarrow} \iota(j) \right), v \right) \text{ s.t. } \varphi_{\widehat{i}(j)}(\mathsf{d}, \mathsf{p}) \simeq \varphi_{\pi(h(j,...), \varphi_v(\mathsf{d}, \mathsf{p}))}(\varphi_v(\mathsf{d}, \mathsf{p})) \simeq$$

$$\simeq \varphi_j(\varphi_v(\mathsf{d}, \mathsf{p})) \text{ if } j \in \langle \mathsf{d}, \mathsf{p} \rangle$$

# 4 Conclusion

In this paper, we review the main work carried out in formal virology (a.k.a. the abstract theory of computer viruses) in general and in formal approaches to viral propagation in particular. This review covers non-evolving viruses solely; this is justified not only by the fact that these viruses are the most abundant in the wild, but also by the likelihood that virus designers will sooner or later come up with more advanced viruses of this type as a means to counteract progresses in AVT. The task of computer virologists is also to anticipate such advancements in the wild (e.g., Filiol et al., 2005); if viral advancements have been mostly accomplished with viral evolution or mutation, we must anticipate further advancements for non-evolving viruses, and formal advancements at that. Possibly the main objective of formal virology is that of producing AVT methods for hypothetical, anticipated viruses, so that they can be stopped on their tracks even before they start causing harm and damage. For this end, structures in the style of $\mathscr{V}$-structures can be constructed and corresponding detection, analysis, and eradication techniques developed at a purely formal level.